\documentclass[aa]{aa}  

\usepackage{graphicx}
\usepackage{txfonts}
\usepackage{lipsum}
\usepackage{hyperref}
\usepackage{subcaption}         
\usepackage{lscape}             
\usepackage{placeins}           
\usepackage{xspace}
\newcommand{\target}{Roman-EDFS-z10\xspace}
\providecommand{\Euclid}{\textit{Euclid}}
\providecommand{\IE}{\ensuremath{I_{\rm E}}}
\providecommand{\YE}{\ensuremath{Y_{\rm E}}}
\providecommand{\JE}{\ensuremath{J_{\rm E}}}
\providecommand{\HE}{\ensuremath{H_{\rm E}}}

\begin{document}

   \title{An Even Brighter Cosmic Dawn Revealed by Roman and Euclid: An $M_{\rm UV}=-22.5$ Galaxy Candidate at $z\approx 10$}

   \subtitle{}

%
%
%

   \author{Thomas Harvey\inst{\ref{i_mpia}}\corrauth{tomharvey@mpia.de}        
    \and Anna de Graaff\inst{\ref{i_mpia}}\
    \and Rohan P. Naidu\inst{\ref{i_ifa}}\
    \and Pascal Oesch\inst{\ref{i_geneva},\ref{i_dawn},\ref{i_NBI}}\
    \and Gabriel Brammer \inst{\ref{i_dawn},\ref{i_NBI}}
    \and Eduardo Ba\~nados\inst{\ref{i_mpia}}
    \and Silvia Belladitta\inst{\ref{i_mpia},\ref{i_inafbo}}
    \and Rebecca ~A.~A.~Bowler\inst{\ref{i_jbca}}
    \and Daniela Carollo\inst{\ref{i_inaf}}
    \and Christopher J. Conselice\inst{\ref{i_jbca}}
    \and Pratika Dayal\inst{\ref{i_cita},\ref{i_toronto_1},\ref{i_toronto_2}}
    \and Carys J. E. Gilbert\inst{\ref{i_jbca}}
    \and Zhaoran Liu\inst{\ref{i_ifa}}
    \and Jorryt Matthee \inst{\ref{i_ista}}
    \and Alberto Torralba\inst{\ref{i_ista}}
    \and Sune Toft\inst{\ref{i_dawn},\ref{i_NBI}}
    \and John R. Weaver\inst{\ref{i_mit}}\    
    }

   \institute{Max-Planck-Institut f\"ur Astronomie, K\"onigstuhl 17, D-69117 Heidelberg, Germany\label{i_mpia}
    \and 
    Institute for Astronomy, University of Hawai‘i, 2680 Woodlawn Drive, Honolulu, HI 96822, USA\label{i_ifa}
    \and
    Department of Astronomy, University of Geneva, ch. d'Ecogia 16, 1290 Versoix, Switzerland\label{i_geneva}
    \and 
    Cosmic Dawn Center (DAWN), Copenhagen, Denmark\label{i_dawn} 
    \and 
    Niels Bohr Institute, University of Copenhagen, Jagtvej 128, Copenhagen, Denmark\label{i_NBI} 
    \and
    INAF—Osservatorio di Astrofisica e Scienza dello Spazio, Via Gobetti 93/3, I-40129, Bologna, Italy\label{i_inafbo}
    \and 
    Jodrell Bank Centre for Astrophysics, Department of Physics and Astronomy, University of Manchester, Oxford Road, Manchester M13 9PL, UK\label{i_jbca}
    \and
    INAF-Osservatorio Astronomico di Trieste, Via G. B. Tiepolo 11, 34143 Trieste, Italy\label{i_inaf}
    \and 
    Canadian Institute for Theoretical Astrophysics, Toronto, ON M5S 3H8, Canada\label{i_cita}
    \and
    David A. Dunlap Department of Astronomy \& Astrophysics, University of Toronto, 50 St George Street, Toronto, Ontario M5S 3H4, Canada\label{i_toronto_1}
    \and
    Department of Physics, 60 St George St, University of Toronto, Toronto, ON M5S 3H8, Canada\label{i_toronto_2}
    \and
    Institute of Science and Technology Austria (ISTA), Am Campus 1, 3400 Klosterneuburg, Austria\label{i_ista}      
    \and
    MIT Kavli Institute for Astrophysics and Space Research, 77 Massachusetts Ave., Cambridge, MA 02139, USA\label{i_mit}
    }
   \date{}

  \abstract{
   The James Webb Space Telescope has found surprisingly luminous galaxies at $z\gtrsim10$ that exceed many pre-launch empirical and model expectations. Whether even more extreme early galaxies exist is unclear, as the modest survey volumes probed by JWST are limited to $M_{\rm UV}\gtrsim-22$ galaxies. 
   Here we exploit the wide-area imaging capabilities of the \textit{Roman} Space Telescope to search for ultra-luminous $z>8.5$ galaxies in the public commissioning images covering 0.66~deg$^{2}$ of the \textit{Euclid} Deep Field South. We identify one candidate, \target, at $z_{\rm phot}=9.97\pm0.16$ with $M_{\rm UV}=-22.5$, which is also independently detected in \Euclid\ DR1 \JE{} and \HE{}. \target\ is marginally spatially resolved ($r_{\rm e,maj}\approx400\,$pc) and we infer a star formation rate of approximately $30~M_\odot\,{\rm yr}^{-1}$, possibly pointing to a strong starburst.  
   If confirmed, \target\ would be the most luminous galaxy known to date at $z>9.5$, being approximately 1 mag brighter than GN-z11.  The implied number density of $4.1^{+9.4}_{-3.4}\times10^{-7}~{\rm Mpc^{-3}\,mag^{-1}}$ (dropping to $1.1^{+2.4}_{-0.9}\times10^{-7}~{\rm Mpc^{-3}\,mag^{-1}}$ if \target\ is unique across the $\sim$2.5\,deg$^2$ searched by JWST and \textit{Roman}) is consistent only with the shallower extrapolations of the JWST UV luminosity function. \target\ is most readily explained by recent models that reduce dust attenuation, weaken stellar feedback, or adopt a top-heavy initial mass function, whereas models without these changes predict fewer than 0.1 galaxies this luminous in this volume. Spectroscopic confirmation of \target\ will be critical to firmly establish this first estimate of the bright end of the luminosity function, validate the photometric selection on which these larger samples will rely, and to reveal the physical processes powering extremely luminous early galaxies. }


\titlerunning{A Bright Cosmic Dawn Revealed by Roman and Euclid}
\authorrunning{Harvey et al.}

   \maketitle
   \nolinenumbers

\section{Introduction}

The James Webb Space Telescope (JWST) has uncovered an unexpected population of UV-luminous galaxies at $z>9$ \citep[e.g.][]{Naidu2022,Donnan2024,Adams2024,Harikane2025,Conselice2025,Fontana2026} that were not predicted by most pre-launch galaxy evolution models \citep[e.g.][]{Dayal2014,Mason2015b,Vogelsberger2020,Behroozi2020,Lovell2021}. A wide range of physical models have been proposed to explain this excess: a higher star formation efficiency, driven by dense gas \citep{Somerville2025} or by feedback that is weak or absent at early times \citep{Dekel2023,Li2024,Cantarella2026}; bursty star formation \citep{Mason2023,Shen2023,Sun2023, Nikopoulos2026}; a top-heavy stellar initial mass function \citep{Yung2024,Hutter2025,Mauerhofer2025}; negligible dust attenuation \citep{Ferrara2023}; Very massive stars \citep[VMS][]{Chen2026, Nagele2023, Nakane2026, Naidu2026, Yang2026, Torralba2026} and a contribution from accreting black holes \citep{Hegde2024, Maiolino2024, Napolitano2025}. At the luminosities that JWST can constrain within its modest survey volumes (typically ten to a few hundred sq. arcmin per field), these models all predict broadly similar luminosity functions. However, the models begin to deviate at the bright end, as they span more than two orders of magnitude in number density at $z\approx10$ and $M_{\rm UV}<-22$ \citep[][]{Fontana2026, Allen2026}. The models also predict different physical properties, clustering, and spectral signatures \citep[e.g.][]{Munoz2023,Dekel2023,Li2024,Ferrara2023,Cameron2024}.

This ultra-bright regime is largely out of reach of surveys conducted with JWST to date. Fits to the JWST luminosity functions predict 0.4--3 galaxies with $M_{\rm UV}<-22$ per square degree at $9.5<z<10.5$ \citep{Harikane2025,Fontana2026}, and the widest JWST searches have each covered at most 0.6\,deg$^2$ \citep{Casey2024,Franco2025, Kreilgaard2026,Weibel2026, McLeod2026}. The most luminous galaxy confirmed at $z>9.5$ to date remains GN-z11 at $z=10.60$ and $M_{\rm UV}=-21.5$, selected with the \textit{Hubble} Space Telescope and Spitzer \citep{Oesch2016,Bunker2023}. Ground-based near-infrared surveys probe wider areas and have yielded brighter candidates at $z\approx10$--13 \citep{Bowler2020,Harikane2022HD}. However, follow-up spectroscopy with JWST/NIRSpec for three such bright candidates showed these are quiescent galaxies at $z\approx3$--4 \citep{Harikane2025}. With only a few broadband photometric filters, a Lyman break at $z\approx10$ is difficult to distinguish from a Balmer break at lower redshift or from the spectrum of a cool dwarf star; notably, this limitation applies not only to ground-based photometric searches, but also to searches with wide-area space telescopes such as \Euclid\ \citep{Allen2026}.

Measuring the ultra-bright end of the high-redshift galaxy population therefore requires near-infrared imaging over at least several square degrees, with sufficient filter coverage and depth to reliably constrain the Lyman break. This has become available with the launch of the \textit{Nancy Grace Roman Space Telescope} on August 30, 2026 \citep{Akeson2019,Perkins2024}. A single pointing of its Wide Field Instrument \citep[WFI;][]{Schlieder2024} covers 0.28\,deg$^2$ with up to 8 filters available between 0.5 and 2.3\,$\mu$m. Two of the core surveys of \textit{Roman} will image the extragalactic sky in a subset of these filters \citep{ROTAC2025}. 

The recent publicly released \textit{Roman} commissioning data has already proven fruitful, yielding luminous candidates at $z\approx8$--11 across a variety of blank fields and lensing clusters \citep{Li2026,Kokorev2026,Liang2026}. Here we report a search for UV-luminous $z\approx10$ galaxies in 0.66\,deg$^2$ at the centre of the \Euclid\ Deep Field South \citep[EDF-S;][]{Mellier2025}. The imaging was taken during commissioning to demonstrate the strategy of Roman's High Latitude Time Domain Survey (HLTDS), and it overlaps with deep \Euclid\ and \textit{Spitzer} data. We identify a single candidate, \target, at $z_{\rm phot}=10.0$ with $M_{\rm UV}=-22.5$. We describe the data products, catalogue creation and high-redshift selection in Sec.~\ref{sec:data}. In Sec.~\ref{sec:target} we present \target\ and its observed properties, and we place it in the context of other luminous high-redshift galaxies and galaxy formation models in Sec.~\ref{sec:discussion}, summarized in Sec.~\ref{sec:summary}. Throughout, we adopt the cosmology of \citet{Planck2020}, in which 1\arcsec\ corresponds to 4.25\,kpc at $z=10.0$, and AB magnitudes.

\section{Data and selection}
\label{sec:data}

\subsection{Data}
The WFI observed a 0.73\,deg$^2$ area of the EDF-S during commissioning (programme 1062), in the F062, F087, F106, F129, F158, and F184 filters, in two epochs on September 29 and October 11, 2026. At the position of \target\ there are six exposures per filter, giving 0.51\,h on source in F062 to F158 and 0.68\,h in F184. The data became public in December 2026. As part of the ``Roman Rally'' hosted at Max Planck Institute for Astronomy (MPIA)\footnote{\url{https://roman-science-collaboration.github.io/roman-rally/}}, we downloaded the Level~2 exposures (processed with \texttt{romancal} 1.2.0, CRDS context \texttt{roman\_0104}) from the Mikulski Archive for Space Telescopes. Each exposure was destriped, a smooth 2D background model was subtracted, and the astrometry was tied to \textit{Gaia} DR3 \citep{GaiaDR3}. Early commissioning results report time-dependent flux variation due to ice-buildup on the WFI\footnote{\url{https://roman-docs.stsci.edu/roman-news-hub/roman-commissioning-datasets/commissioning-data-considerations}}, so we measured the relative flux calibration between the two epochs, finding a 13\% difference in F062 and by 0.1--1.2\% in the other five filters. We corrected this by scaling each epoch to the median of the two in every filter. We tested the absolute flux scale against public catalogues: \Euclid\ DR1 \citep{EuclidDR1} and Q1 \citep{EuclidQ1} in the near-infrared bands, the VISTA Hemisphere Survey \citep{McMahon2013} in F129 to F184, and the DESI Legacy Imaging Surveys DR10 \citep{Dey2019} in F062 and F087. Comparing the predicted brightnesses of standard stars to those we measure in our exposures, we find agreement to within 0.01-0.02 magnitudes in all filters. We then used \textsc{spizzle}\footnote{\url{https://github.com/mpi-astronomy/spizzle}} to drizzle the individual exposures onto a 0\farcs055 pixel grid with weights given by the inverse sky variance of each exposure.

These mosaics reach 5$\sigma$ point-source depths of 27.6, 27.3, 27.2, 27.2, 27.1, and 26.8\,mag (AB) from F062 to F184. We detected sources using \textsc{sep} \citep{Barbary2016,Bertin1996} on a stack of the F106 to F184 mosaics, measured colours in circular apertures of diameter 0\farcs5 on images that were matched to a common point spread function (PSF; using F184, the longest wavelength filter), and scaled the aperture fluxes to total using the Kron flux in the detection image. As these exposures were taken before the final focus, we constructed our own PSF models by stacking 1500 bright, unsaturated, isolated stars per band on a super-sampled grid. The stacked PSFs have a full width at half maximum of 0\farcs17 in F062, rising to 0\farcs19 in F158 and 0\farcs20 in F184, with ellipticities of 0.01--0.03.

\subsection{High-redshift Candidate Selection}
Given the relatively shallow depth of this early Roman dataset, our aim was to search for only the brightest $z>8.5$ galaxy candidates by utilizing strict selection criteria to reject low-redshift interlopers, brown dwarfs and artefacts. We imposed a magnitude cut of $\rm{F158}<25$, required a strong Lyman break of ${\rm F106}-{\rm F158}>1.0$, and non-detections ($<2\sigma$) in F062, F087 and F106. To reject red low-redshift interlopers we also required a colour cut in the rest-UV of ${\rm F158}-{\rm F184}<0.6$, which corresponds to a UV continuum slope $(\beta)$ of 1.6: this removes only the reddest low-redshift interlopers. We rejected artefacts more compact than the PSF in F158, requiring $f(<0\farcs4)/f(<0\farcs2) > 1.75$; we note that we did not remove any artefacts via visual inspection, and used only this automated flagging. 

Following this, we measured photometric redshifts using \textsc{eazy-py} \citep{Brammer2008}, using the \textit{sfhz\_blue\_agn} templates\footnote{\url{https://github.com/gbrammer/eazy-photoz/tree/master/templates/sfhz}} and a 2\% error floor, motivated by the zeropoint and calibration uncertainties discussed above. We used these results to make further cuts to our sample, requiring a $z\geq8.5$ solution, $P(z>6)\geq0.6$, and $\Delta\chi^2\geq9$ between the best solutions at $z<5$ and $z>6$, to ensure only candidates with dominant high-redshift solutions are kept. We also reject sources which can be well-fitted by brown dwarf SEDs by fitting the PHOENIX stellar models \citep{Husser2013}, Sonora \citep{Marley2021,Karalidi2021,Morley2024,Mukherjee2024}, ATMO\,2020 \citep{Phillips2020}, and LOWZ \citep{Meisner2021} brown-dwarf grids, and requiring a $\Delta\chi^2\geq9$ difference between the best cool dwarf and galaxy solution.

\section{\target}
\label{sec:target}
\subsection{A robust high-redshift candidate}

\begin{figure*}
    \centering
    \includegraphics[width=\linewidth]{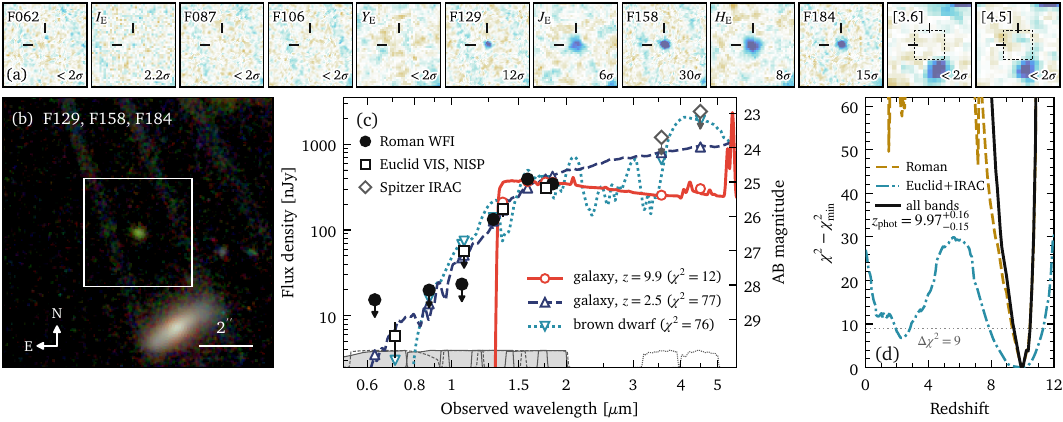}
    \caption{\target\ in the public \textit{Roman}, \Euclid, and \textit{Spitzer} data. (a) Cutouts in wavelength order, 4\arcsec\ on a side for \textit{Roman} and \Euclid\ and 11\farcs4 for \textit{Spitzer}/IRAC, labelled with the significance of the flux at the position of the source. The colour scale is symmetric about the sky level and spans $\pm8\sigma$ of the sky noise, with positive values in blue and negative values in orange. (b) 10\arcsec\ colour image (\citealt{Lupton2004} scaling) constructed from the \textit{Roman} F129, F158, and F184 mosaics. (c) The SED, shown with $2\sigma$ upper limits in case of non-detections. The curves are the best-fitting galaxy model (solid), the best model at $z<6$ (dashed), and the best brown-dwarf model (dotted), fitted to the \textit{Roman} and \Euclid\ \IE, \YE, \JE, and \HE\ fluxes with the IRAC channels as upper limits. Open symbols on the curves show their synthetic photometry. (d) $\chi^2$ as a function of redshift relative to its minimum, for just the \textit{Roman} bands (dashed), just Euclid+IRAC (dot-dashed) and for all twelve bands (solid). The dotted line indicates the threshold used in our selection.}
    \label{fig:fig1}
\end{figure*}

Our selection criteria result in a single candidate, without visually removing any sources, which forms the focus of this paper. 
This candidate, J035558.21$-$490410.4, hereafter dubbed \target, has ${\rm F158}=24.92$ (detected at $30\sigma$) with an \textsc{eazy} redshift of $z=9.97\pm0.16$. It is undetected in F062, F087, and F106, where the measured fluxes are all within $1\sigma$ of zero, and it is detected at $12\sigma$ in F129 and $15\sigma$ in F184. 
Figure~\ref{fig:fig1} shows its spectral energy distribution (SED) and the \textit{Roman} cutouts. There is a strong break between F106 and F158, with ${\rm F106}-{\rm F158}>3.2$ at $2\sigma$. The F129 flux is fainter than the F158 flux by 1.2\,mag, which places the break inside F129. The best-fit model has $\chi^2=2.9$ for the six bands. The best solution at $z<6$, a red galaxy at $z=1.5$, is disfavoured by $\Delta\chi^2=50$: a break this strong at low redshift requires a red continuum, which the F158 and F184 fluxes do not show. The best brown-dwarf model, a 900\,K T dwarf, is disfavoured by $\Delta\chi^2=52$. 

\target\ is located at RA. $03^{\rm h}55^{\rm m}58\fs21$ and Dec. $-49\degr04\arcmin10\farcs4$. This position lies within the \Euclid\ and \textit{Spitzer} coverage of EDF-S \citep{Mellier2025,Moneti2022}. Having selected \target\ from the \textit{Roman} data, we used these public images to test the high-redshift solution with independent data and to refine the photometric redshift. We re-measured the \Euclid\ fluxes directly from the DR1 mosaics \citep{EuclidDR1} in 0\farcs6 diameter circular apertures, because the fluxes in the public catalogue are biased by the halo and diffraction spikes of a nearby bright star (8\farcs9 away). We fitted the images from the \textit{Spitzer} Infrared Array Camera (IRAC) with empirical PSFs at the positions of the source and its neighbours.

The \Euclid\ near-IR data support the high-redshift interpretation. \target is detected at 5.6$\sigma$ in \JE\ and 8.4$\sigma$ in \HE, and is undetected in \YE. These independent measurements also rule out a transient source. The photometry in all bands is given in Table~\ref{tab:phot}, and the \Euclid\ cutouts are also shown in Figure~\ref{fig:fig1}. Fitting the \Euclid\ NISP and IRAC data without \textit{Roman} gives $z_{\rm phot}=9.7^{+0.6}_{-0.7}$, consistent with the \textit{Roman}-only result. We note that selecting this candidate from \Euclid\ alone would not pass our $\Delta\chi^2$ test, preferring the high-redshift solution by only $\Delta\chi^2=7$, as we also show in the figure. Our fiducial fit uses the six \textit{Roman} bands, \IE, \YE, \JE, and \HE, and the two IRAC channels as upper limits. We find $z_{\rm phot}=9.97^{+0.16}_{-0.15}$, with $\chi^2=12.4$, and it further disfavours the best $z<6$ and the brown dwarf solutions. The position in the \Euclid\ MER catalogue \citep{Euclid2026:MER} is within 0\farcs013 of our source, which is within the expected alignment error, with no evidence for proper motion, although the time baseline is only around two years. As discussed below in Sec.~\ref{sec:physical_prop}, \target\ is spatially resolved when compared to nearby stars; combined, this provides strong evidence against a substellar dwarf. 

However, whereas a $z\approx10$ galaxy should be undetected in \IE, the public Euclid DR1 catalogue lists a positive flux at the position of \target. Upon visual inspection, we find that most of this flux can be attributed to background emission from the wings and diffraction spikes of two bright stars, which rotate between visits and are not rejected in the public mosaic. We therefore created a custom stack from the single-visit exposures, leaving out three of the 11 visits in which a spike or a diffuse band from the brighter star crosses the source, and measured the flux above the local background. A residual excess of $5.9\pm2.7$\,nJy remains: $2.2\sigma$ in an aperture of 0\farcs3 diameter and $1.2\sigma$ in one of 0\farcs5, which is a 4.6\,mag break measured against F158. We stress that there is no counterpart to this emission in the \textit{Roman} imaging. The F062 and F087 filters together cover the wavelengths of \IE, and F106 lies redward of it while still entirely blueward of the break at this redshift. Yet, the inverse-variance mean of the \textit{Roman} bands, reaching the same depth as the \textit{Euclid} \IE\ band, shows no detection ($-0.6\pm2.7$\,nJy) even in a 0\farcs2 diameter aperture, and the two measurements therefore differ by $1.7\sigma$. 
We note that the best-fitting $z<6$ template and the best brown dwarf template predict a detection at 6 and 3\,nJy in \IE, respectively, but that both these templates appear excluded by the other bands.
Although we cannot formally exclude that the excess emission in \IE\ is real, we conclude that this excess is likely noise or residual contamination and \target\ therefore remains a valid high-redshift candidate until its redshift is spectroscopically confirmed.

\target is not detected in either IRAC channel, further supporting a high-redshift solution, as the low-redshift and stellar solutions require a rising flux density in IRAC ch1 and ch2. The constraining power of the IRAC data, however, is modest, because the wings of two bright stars are not well-subtracted at the source position. We therefore use the IRAC data only as upper limits, with $1\sigma$ uncertainties of 0.6\,$\mu$Jy at 3.6\,$\mu$m and 1.2\,$\mu$Jy at 4.5\,$\mu$m. When fitted without IRAC, the best $z<6$ solution predicts 1.8\,$\mu$Jy at 3.6\,$\mu$m and 2.7\,$\mu$Jy at 4.5\,$\mu$m, whereas the $z\approx10$ solution predicts 0.25 and 0.30\,$\mu$Jy. With the limits included, the $z<6$ solution moves from $z=1.5$ to $z=2.5$ and $\Delta\chi^2$ rises from 59 to 65.

\begin{table}
\caption{Photometry of \target.}
\label{tab:phot}
\centering
\begin{tabular}{l c r}
\hline\hline
Band & $\lambda$ ($\mu$m) & $f_\nu$ (nJy) \\
\hline
F062 & 0.62 & $-5.5\pm7.6$ \\
F087 & 0.87 & $-7.2\pm9.7$ \\
F106 & 1.06 & $1.9\pm10.5$ \\
F129 & 1.29 & $132.9\pm13.8$ \\
F158 & 1.58 & $391.5\pm27.6$ \\
F184 & 1.84 & $344.2\pm30.9$ \\
\hline
\IE & 0.72 & $5.9\pm2.7$ \\
\YE & 1.08 & $-22.6\pm28.7$ \\
\JE & 1.37 & $174.0\pm31.1$ \\
\HE & 1.77 & $311.7\pm37.2$ \\
\hline
IRAC [3.6] & 3.6 & $<1200$ \\
IRAC [4.5] & 4.5 & $<2400$ \\
\hline
\end{tabular}
\tablefoot{Total fluxes, corrected for Galactic extinction using \citep{Schlafly2011}. The \Euclid\ fluxes are our custom measurements on the public DR1 mosaics; \IE\ is from our co-addition of eight single-visit mosaics. The IRAC values are $2\sigma$ upper limits. Quoted errors include 6\% uncertainty in the total flux correction, which is excluded when SED fitting as it is colour-independent.}
\end{table}

Finally, because the templates of \textsc{eazy} do not include heavily obscured young starbursts, we also fitted the twelve bands with \textsc{Bagpipes} \citep{Carnall2018}, leaving the star formation history and the attenuation curve free (described in detail in Appendix~\ref{app:bagpipes}). At $z>6$ these fits give $z\approx10.0$. The only solution at $z<6$ within $\Delta\chi^2=10$ of them is a starburst approx. 10\,Myr old at $z=1.21$, behind $A_V\approx4$\,mag of dust with an attenuation curve steeper than that of the Small Magellanic Cloud, in which H$\alpha$ falls just redward of F129. Such a dust law is very unlikely, as high attenuation is usually seen alongside grey dust curves, not very steep ones \citep{Salim2018}. It is disfavoured by $\Delta\chi^2=3.7$ and by a factor of $\sim$4000 in evidence, and it predicts an H$\alpha$ line of $6\times10^{-17}$\,erg\,s$^{-1}$\,cm$^{-2}$ at 1.45\,$\mu$m. The available \textit{Roman} prism spectrum of the source shows no such line, which excludes this solution at $4.7\sigma$ (see Appendix~\ref{app:prism}).

We also test a template derived from the NIRSpec/PRISM spectrum of CEERS-93316 or the ``Schr\"odingers galaxy", a $z=4.9$ galaxy which was found as a $z=16$ galaxy candidate in early JWST observations \citep{ArrabalHaro2023,Naidu2022b,Donnan2023}. The template's best fit to the twelve fiducial bands is at $z = 2.54$ with $\chi^2=79$, against 12.8 for the $z \approx 10$ model, so it is disfavoured by $\Delta \chi^2=66$ and is no better than the best \textsc{eazy} solution below $z = 6$.

\subsection{Physical properties}
\label{sec:physical_prop}

\begin{figure}
    \centering
    \includegraphics[width=\linewidth]{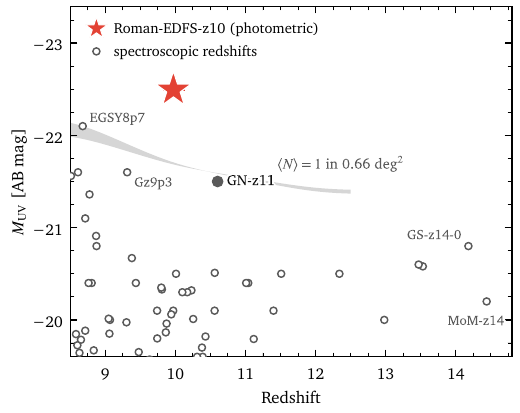}
    \caption{Absolute UV magnitude against redshift. The star is \target\ at its photometric redshift. Open circles are galaxies at $z>8.5$ with published spectroscopic redshifts, each at the $M_{\rm UV}$ given by its source \citep{Harikane2024,Harikane2025,Fujimoto2024,Wang2023,Schaerer2024,CurtisLake2026,Scholtz2025,Donnan2025,Kokorev2025,RobertsBorsani2025,Naidu2026,Donnan2026a,Donnan2026b,Akins2026,Tang2026,Li2026}; GN-z11 \citep{Bunker2023} is the filled circle.  The grey band is the magnitude brighter than which one galaxy per unit redshift is expected in the 0.66\,deg$^2$ of the survey, between the double power-law and Schechter fits of \citet{Harikane2025}. \target stands out for being $\approx$1.0\, mag brighter than GN-z11.} 
    \label{fig:muv}
\end{figure}

Next, we estimate the physical properties of \target under the assumption that the $z\simeq10$ solution is accurate. The fiducial fit gives an absolute UV magnitude of $M_{\rm UV}=-22.49\pm0.08$. This implies \target is $\sim$1.0\,mag brighter than GN-z11 at $z=10.6$ \citep[$M_{\rm UV}=-21.5$;][]{Bunker2023, Tacchella2023} and brighter than every galaxy with a spectroscopic redshift above 8.5 in the compilation of Fig.~\ref{fig:muv}; the most luminous of these, EGSY8p7 at $z=8.68$, has $M_{\rm UV}=-22.1$ \citep{Zitrin2015, Harikane2024}.
Three bands lie entirely redward of the Lyman break: F158, \HE, and F184, sampling rest-frame wavelengths of 1440--1680\,\AA. We measure a UV slope of $\beta=-3.0\pm0.5$ by fitting a power law to these three fluxes. The two \textit{Roman} bands alone have ${\rm F158}-{\rm F184}=-0.14\pm0.09$, or $\beta=-2.9\pm0.5$. The UV continuum is therefore blue, but the slope itself is poorly constrained due to the limited rest-frame wavelength coverage spanned by the three bands (240\,\AA).

We model the source morphology by fitting the F158 image with \textsc{pysersic} \citep{Pasha2023}. Importantly, we find that an exponential profile is significantly preferred over a point source morphology, by $\Delta\chi^2=80$, being marginally resolved with a half-light radius along the major axis of $r_{\rm e}=0\farcs094\pm0\farcs009$ ($0.40\pm0.04$\,kpc at $z=10.0$). We perform an independent fit to the F184 image, finding a similar result. To further test the possible point source nature of \target, we inject stars scaled to the flux of \target\ to regions of blank sky; these return $\Delta\chi^2<30$ in all 45 trials. A dwarf star would be an unresolved point source, and our size estimate therefore provides further evidence against this alternative explanation. We also tested a two-component morphological model (as in, e.g., \citealt{Tacchella2023}), but find that adding a point source to the exponential improves the fit only marginally ($\Delta \chi^2$ = -5 to -6 for three extra parameters in F158 and F184, with AIC neutral and BIC favouring the exponential alone). A point source is therefore not required, but one contributing up to about 50–60\% of the flux (95\% confidence; median 28\%) cannot be excluded.

The UV luminosity corresponds to an unobscured star formation rate of ${\rm SFR_{UV}}\approx30\,M_\odot\,{\rm yr^{-1}}$ for a \citet{Chabrier2003} initial mass function \citep{Madau2014}, and with the measured size to a surface density of $\Sigma_{\rm SFR}\approx30\,M_\odot\,{\rm yr^{-1}\,kpc^{-2}}$. We do not attempt to estimate the stellar mass from SED fitting, as we detect only the rest-frame UV. However, scaling relations and galaxies of similar luminosity suggest $\log(M_\star/M_\odot)\approx9.3$, with an uncertainty of at least 0.5\,dex \citep{RojasRuiz2025, Stefanon2021}. This would imply a specific star formation rate of $\approx10^{-7.8}$\,yr$^{-1}$ and a stellar mass surface density of $\Sigma_\star=M_\star/(2\pi r_{\rm e}^2)\approx10^{9.3}\,M_\odot\,{\rm kpc^{-2}}$. 

We tested whether gravitational lensing boosts the apparent magnitude of the source and thereby the inferred physical properties. A $z_{\rm phot}\approx0.5$ galaxy with ${\rm F158}=20.7$ lies 3\farcs8 from \target. Treating it as a singular isothermal sphere with a velocity dispersion of 110--140\,km\,s$^{-1}$, estimated from its stellar mass and luminosity, gives a magnification of $\mu<1.1$. The estimate is uncertain, mainly because the redshift of the galaxy is poorly constrained ($0.1<z_{\rm phot}<0.9$). We therefore do not correct for it, but stress that the effect on the inferred physical parameters is small: $M_{\rm UV}$ would be fainter by up to 0.1\,mag, the size smaller by $<$5\%, and the star formation rate lower by $<$10\%, and the surface densities would be unchanged.

\section{Discussion}
\label{sec:discussion}

\subsection{The brightest galaxy at $z=10$?}

Among galaxies with spectroscopic redshifts, \target\ (if confirmed) stands out as the brightest galaxy at its epoch (Fig.~\ref{fig:muv}). Above $z=9.5$ only GN-z11 is brighter than $M_{\rm UV}=-21$; published values for its magnitude range from $-21.5$ to $-21.9$ \citep{Bunker2023,Tang2026}; \target is thus brighter by 0.6--1.0\,mag, and it is 1.7\,mag brighter than every other confirmed galaxy at these redshifts \citep{Harikane2025}. Even photometric candidates from space-based imaging are not brighter: at $9.5<z<11$ they reach $M_{\rm UV}\approx-21.5$ in COSMOS-Web \citep{Casey2024} and $-21.6$ in the other \textit{Roman} commissioning fields, whose more luminous candidates lie at $z_{\rm phot}=8.1$--8.7 \citep{Li2026,Kokorev2026,Liang2026}, with the exception of \cite{Turner2026}, who report a number of candidates up to $z\sim 13$ at $M_{\rm UV} <-22.5$ in Abell 3128 but caution that they expect a high contaminant fraction. 

More luminous candidates at $z\gtrsim10$ have been reported from ground-based near-IR surveys, but were recently ruled out by JWST follow-up spectroscopy: those with $M_{\rm UV}\lesssim-23$ that were observed with JWST turned out to be quiescent galaxies at $z=2.6$--4.0 \citep{Bowler2020,Harikane2022HD,Harikane2025}. They had been preferred at high redshift by only $\Delta\chi^2>4$, in shallow ground-based and \textit{Spitzer} photometry, and \citet{Harikane2025} estimate that if 0.2\% of such galaxies scatter into a selection, they outnumber real galaxies at $M_{\rm UV}\lesssim-22$. The evidence for \target\ is stronger, with $\Delta\chi^2=65$, and a break of more than 3.2\,mag below a blue continuum that is measured independently by \textit{Roman} and \Euclid. The history of such candidates nonetheless argues for caution until a spectrum is obtained.

\begin{figure}
    \centering
    \includegraphics[width=\linewidth]{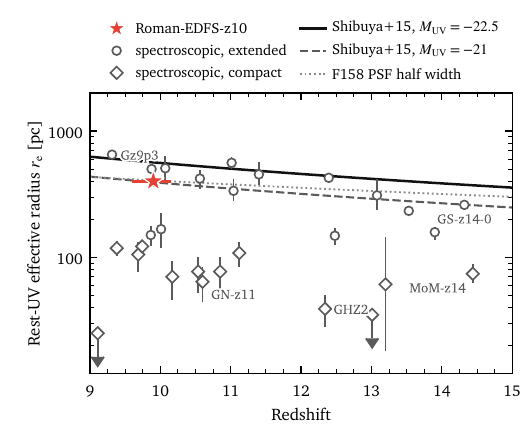}
    \caption{Rest-frame UV effective radius against redshift. The star represents \target\ at its photometric redshift, with the effective radius taken from an exponential fit to the F158 image. Open symbols are spectroscopically confirmed galaxies from the compilation of \citet{Harikane2025}, corrected for magnification where lensed. The solid and dashed lines are the relation of \citet{Shibuya2015}, measured at $z=0$--8 and extrapolated, at the luminosity of \target\ and at $M_{\rm UV}=-21$. The dotted line is half the full width at half maximum of the F158 PSF. Galaxies at high-redshift have been suggested to separate into two groups: compact ($r_e \sim 0.1$kpc, diamonds), often accompanied by high-ionisation lines \citep[[diamonds; e.g. GN-z11, GHZ2, and MoM-z14;][]{Bunker2023,Tacchella2023,Castellano2024,Naidu2026}, and extended, with weaker or undetected UV lines \citep[circles, e.g.;][]{ArrabalHaro2023,Carniani2024,Boyett2024,Kokorev2025,Ono2025,Donnan2026a}, the category in which \target\ appears to fall.}
    \label{fig:size}
\end{figure}

Several explanations have been proposed for the physical mechanisms powering luminous high-redshift galaxies. Spectroscopy of UV-luminous sources has revealed high-density, high-ionisation lines in the most compact sources  \citep{Bunker2023,Castellano2024,Topping2024,Naidu2026}, which may point to an accreting supermassive black hole \citep{Maiolino2024}, a nuclear starburst \citep{Tacchella2023,Senchyna2024}, or a dense cluster hosting very massive stars with masses $\geq100\,M_\odot$ \citep[][]{Vink2023,Chen2026,Nakane2026,Tang2026b,Torralba2026}. 
At slightly lower redshift ($z\simeq 6.7$), \cite{Yang2026} has already identified two ultra-luminous galaxies ($M_{\rm UV} \sim -23$) initially selected as quasar candidates, but later shown with NIRSpec spectroscopy to instead be star-forming galaxies with strong \ion{He}{ii} and wind signatures, possibly powered by very massive stars ($\geq 100 \rm{M}_\odot$), demonstrating that AGN are not required to drive these UV luminosities in the early universe. 

However, the luminous galaxies confirmed at $z\gtrsim9$ have been found to fall into two groups \citep{Harikane2025}: compact sources with $r_{\rm e}\lesssim0.1$\,kpc for which their spectra reveal strong emission lines, such as GN-z11, GHZ2, and MoM-z14 \citep{Tacchella2023,Castellano2024,Naidu2026}, and extended sources with $r_{\rm e}\approx0.2$--0.5\,kpc and weak lines, such as JADES-GS-z14-0 \citep{Carniani2024}. With $r_{\rm e}\approx0.4$\,kpc, \target\ appears to belong to the group of extended sources, as shown in Fig.~\ref{fig:size}. It lies 0.15\,dex below the size--luminosity relation of \citet{Shibuya2015} extrapolated to $z=10$, although within the scatter, and its $\Sigma_{\rm SFR}$ is 8 and 16 times lower than those of PFAC-z8 and GN-z11 \citep{Li2026}. The \textit{Roman} candidates of similar size at $z\approx10$ are a magnitude fainter \citep[$r_{\rm e}= 0.26-0.40$\,kpc;][]{Kokorev2026,Liang2026}. 

Based on this comparison to high-redshift sources of similar size, albeit lower luminosity, we therefore speculate that the luminosity of \target may be powered by intense star formation spread over an extended structure. This would be consistent with the scenario proposed by \citet{Harikane2025}, who suggest that the high UV luminosities of such extended galaxies may be attributed to merger-driven starbursts \citep[see also][]{Harikane2026}. However, a significant contribution from an active galactic nucleus (AGN) or very massive stars cannot be ruled out, as we cannot exclude a multi-component structure of a compact centre and extended disk (Sec.~\ref{sec:physical_prop}). A contribution from AGN to the UV light would be plausible. Matching the abundance of \target\ to that of dark matter haloes places it in a halo of $M_{\rm h}\approx2\times10^{11}\,M_\odot$ at $z\approx10$; in haloes of this mass, black holes grown from heavy seeds ($10^{3-5}\,M_\odot$), or from light seeds ($\sim100\,M_\odot$) accreting above the Eddington rate, can reach $M_{\rm BH}/M_\star>0.1$ with bolometric luminosities of $10^{44-46}$\,erg\,s$^{-1}$ by this redshift \citep{Dayal2026}. Ultimately, understanding the nature of \target and its place within these proposed physical explanations will require detailed follow-up spectroscopy.

\subsection{Number density and implications}

\begin{figure}
    \centering
    \includegraphics[width=\linewidth]{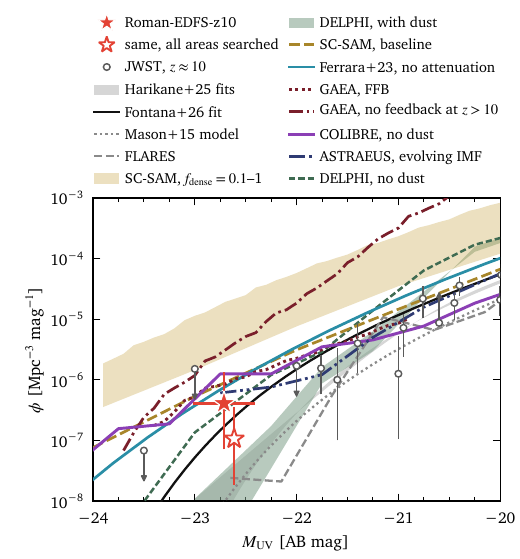}
        \caption{Bright end of the UV luminosity function at $z\approx10$. The filled star is \target: one object in 0.66\,deg$^2$, $\Delta z=1$, and $-23.0<M_{\rm UV}<-22.4$, with Poisson uncertainties \citep{Gehrels1986} and no completeness correction. The open star, offset for clarity, assumes that \target\ is unique in the $\sim$2.5\,deg$^2$ searched so far with JWST and \textit{Roman}. Open circles are JWST measurements at $9.5\le z\le10.5$ \citep{Harikane2025,Whitler2025,Weibel2026,Adams2024,Kreilgaard2026}; arrows are limits. The grey band spans the double power-law and Schechter fits of \citet{Harikane2025}, and the black line is the evolving Schechter fit of \citet{Fontana2026}. Grey lines are models that predate JWST \citep{Mason2015b,Lovell2021,Vijayan2021}. Coloured curves and bands are later models, with the variants named in the legend: SC-SAM \citep{Somerville2025}, the attenuation-free model \citep{Ferrara2023}, GAEA \citep{Cantarella2026}, COLIBRE \citep{Lu2026}, ASTRAEUS \citep{Hutter2025}, and DELPHI \citep{Mauerhofer2025}.}
    \label{fig:lf}
\end{figure}

We estimate the number density implied by the detection of \target\ in this volume. Our search covers an effective area of 0.66\,deg$^2$: the six \textit{Roman} bands together cover 0.73\,deg$^2$, but $\sim$9\% of this is lost to the masks around bright stars and their diffraction spikes, image artefacts, and the edges of the mosaic. Over $\Delta z=1$ centred on $z=10.0$, this area corresponds to a comoving volume of $4.1\times10^{6}$\,Mpc$^3$. Our selection is limited to ${\rm F158}<25.0$, which at $z=10.0$ corresponds to $M_{\rm UV}<-22.4$; \target\ is only 0.08\,mag brighter than this limit. We are therefore complete only for galaxies as least as luminous as \target, and we place our measurement in a bin that ends at the selection limit, $-23.0<M_{\rm UV}<-22.4$. One galaxy in this bin gives $\phi=4.1^{+9.4}_{-3.4}\times10^{-7}$\,Mpc$^{-3}$\,mag$^{-1}$, or a cumulative density of $n(M_{\rm UV}<-22.4)=2.5^{+5.7}_{-2.0}\times10^{-7}$\,Mpc$^{-3}$. We have not corrected for the incompleteness of the colour, signal-to-noise, and $\Delta\chi^2$ criteria within this bin. We plot this point against observed and theoretical UVLF constraints in Fig.~\ref{fig:lf}. 

The above estimates do not account for volume searched in other Roman and JWST surveys which have not reported any sources at this luminosity. We also consider the scenario that \target\ is unique across all JWST and Roman fields surveyed so far, which we estimate as $\sim$2.5\,deg$^2$. Besides our 0.66\,deg$^2$, this total of about 2.5\,deg$^2$ comprises the other \textit{Roman} commissioning fields searched so far, 0.90\,deg$^2$ in the PFAC (Draco) and Abell~3128 fields \citep{Kokorev2026,Li2026,Liang2026}, and the JWST imaging searched at $z\approx10$: 0.54\,deg$^2$ in COSMOS-Web \citep{Franco2025}, 0.28\,deg$^2$ in PANORAMIC \citep{Weibel2026}, 0.11\,deg$^2$ in PRIMER, JADES, and NGDEEP \citep{Donnan2024}, and 0.10\,deg$^2$ in BEACON \citep{Kreilgaard2026}; we assume that each would have recovered a source like \target\ over the same redshift interval. We note that \cite{Turner2026} find a photometrically selected candidate at $z\sim10$ with $M_{\rm UV}=-22.31$, which falls just below our UVLF bin and would not have been selected by our criteria, so we do not include it in this calculation. Dividing the single detection by this area lowers the number density by a factor of 3.9, to $1.1^{+2.4}_{-0.9}\times10^{-7}~{\rm Mpc^{-3}\,mag^{-1}}$, which we show with an open marker in Fig.~\ref{fig:lf}. Our measurements agree with those made in other \textit{Roman} fields, where no candidate this luminous is found and the limit at $9.5<z<11$ is $\phi<6.6\times10^{-7}$\,Mpc$^{-3}$\,mag$^{-1}$ at $M_{\rm UV}=-22.5$ \citep{Kokorev2026}. At $z\approx9$, PFAC-z8 implies the same density as ours, but 0.7\,mag fainter, and is consistent with the luminosity functions measured before JWST \citep{Li2026}. Any excess at this luminosity would then have to emerge between $z\approx9$ and 10.

Whether \target\ represents an excess compared to previous estimates of the UVLF at $z\sim10$ depends on the assumed shape of the bright end, which the JWST data do not constrain at $M_{\rm UV}<-22$ \citep{Fontana2026}. We calculate the expected number of galaxies passing our magnitude threshold in the EDF-S volume, finding that the double power-law and Schechter fits of \citet{Harikane2025} predict only 0.11 and 0.03 galaxies. However, the Schechter fits of \citet{Fontana2026} to the compiled JWST measurements predict 0.55 (evolving fit) and 0.38 ($z=10$ bin), consistent with our single detection. In the conservative case that \target\ is the only such galaxy in the 2.5\,deg$^2$ searched so far with \textit{Roman} and JWST, these predictions increase by a factor of 3.9. Our measurement therefore disfavours the steepest extrapolations and is in good agreement with the shallowest. 

We show comparisons (Fig.~\ref{fig:lf}) to a range of JWST-era simulations and semi-analytic models that are predicted out to $M_{\rm UV}\approx-22.5$ at $z=10$. These model predictions span more than an order of magnitude at high luminosities. Our detection of only a single candidate excludes the probability of more than 4.7 galaxies in this volume at 95\% confidence \citep{Gehrels1986}. Models with dust attenuation and no enhancement of early star formation predict almost no galaxies as luminous as \target\ in our volume: 0.03 for the model of \citet{Mason2015b}, which fixes the star formation efficiency at its $z\approx5$ value, about 0.05 for FLARES \citep{Lovell2021,Vijayan2021}, and fewer than 0.01 for the fiducial DELPHI model \citep{Mauerhofer2025}. Letting the star formation efficiency or the initial mass function evolve with redshift, as in the two revised DELPHI models, raises this only to 0.01 and 0.09, as the more massive galaxies which form are still strongly dust-attenuated. 

The theoretical models that reproduce \target\ are more extreme in their physical assumptions, as they either remove dust attenuation completely, or significantly reduce the effects of feedback. Without attenuation, the same two DELPHI models predict one galaxy, and the attenuation-free model \citep{Ferrara2023}, COLIBRE \citep{Lu2026}, and the baseline SC-SAM \citep{Somerville2025} predict 2.5--3.3. GAEA with feedback-free starbursts predicts 2.6 \citep{Cantarella2026} and ASTRAEUS, in which the initial mass function becomes top-heavy in the most actively star-forming galaxies, predicts 1.5 with its dust attenuation included \citep{Hutter2025}. However, the most extreme models overpredict our measurement. GAEA with feedback switched off at $z>10$ predicts 9, and the SC-SAM with a density-modulated star formation efficiency predicts 9--64 for $f_{\rm dense}=0.1$--1. If \target\ is confirmed at $z\approx10$, it would therefore suggest that the most luminous galaxies at this redshift are nearly unattenuated, form in feedback-free bursts, or have a top-heavy initial mass function, but it would not require the most extreme enhancements to the star-formation efficiency proposed in the literature.

\subsection{Caveats}

Our results are based on a single photometrically selected candidate, and therefore carry a large uncertainty. If follow-up spectroscopy reveals \target is at low redshift, our results instead are an upper limit on the number density at this luminosity. In this case a JWST spectrum would provide a crucial template to find similar contaminants across the full Roman surveys, akin to CEERS-93316 or the ``Schr\"odingers galaxy" at $z=4.9$ found to mimic the SED of $z\sim16$ sources in JWST/NIRCam imaging \citep{ArrabalHaro2023,Naidu2022b,Donnan2023}. 

The likelihood of detecting \target in this field is dependent on the distribution of dark matter haloes, which have a mass-dependent clustering which drives field-to-field scatter larger than Poission statistics predicts, known as cosmic variance. The effect is strongest for luminous galaxies, which occupy rare and highly biased haloes. For a galaxy of this luminosity in our volume, the \textsc{galcv} calculator \citep{Trapp2020} gives a relative cosmic variance of 24\%.
However, given that we detect only a single source, the Poisson interval dominates: the $1\sigma$ confidence interval for one object is 0.173--3.300 \citep{Gehrels1986}, so that the density lies between $0.7\times10^{-7}$ and $1.35\times10^{-6}~{\rm Mpc^{-3}\,mag^{-1}}$. Additionally, we have not measured the completeness of our selection, and \target is also close to our selection limit in F158 where completeness correction is the most important. We therefore consider our measurement a lower limit on the number density within this volume (provided the high-redshift solution is correct). %

\section{Summary and Outlook}
\label{sec:summary}

We report the discovery of \target, an exceptionally bright galaxy candidate at $z_{\rm phot}=9.97^{+0.16}_{-0.15}$ with $M_{\rm UV} = -22.5$ within the EDF-S. \target was selected from \textit{Roman} commissioning imaging data, and independently observed by \textit{Euclid} and \textit{Spitzer}. We demonstrate that both template and SED fitting strongly favour a high-redshift solution over a low-redshift interloper. A brown dwarf is ruled out both by the SED and its spatially-extended morphology. 
If confirmed at $z\sim10$, \target is the most UV-luminous source in the first 500 Myr found to date, being $\sim$1\,mag brighter than the current record holder GN-z11. We speculate that its UV luminosity may be powered by a strong starburst with $\rm SFR_{UV}\approx30\,M_\odot\,yr^{-1}$. 
\target places a first empirical constraint on the bright end ($M_{\rm UV}<-22$) of the UVLF at $z\gtrsim10$, and crucially suggests that there may be an even more extreme population of galaxies than the surprisingly luminous sources already revealed by JWST.

Ultimately, measuring the bright end of the UVLF requires better statistics, and can only be settled by the \textit{Roman} core surveys, in combination with \textit{Euclid}. 
The HLTDS will reobserve the EDF-S field in five filters and with the prism for two years. At the density measured here, $1.5^{+3.5}_{-1.3}$\,deg$^{-2}$, its 5\,deg$^2$ deep tier should contain $\sim$7 $z\gtrsim10$ UV-luminous galaxies and the 19\,deg$^2$ deep tier of the High Latitude Wide Area Survey (HLWAS) approximately 30, against 1--3 for the fits of \citet{Harikane2025} and 11--16 for those of \citet{Fontana2026}. The 2400\,deg$^2$ medium tier of the HLWAS, which utilizes only three bands, can also detect sources like \target but cannot reliably distinguish them from low-redshift interlopers without deep optical and F184 coverage: the $\Delta \chi^2$ between the high and low-redshift solutions drops to 1 for \target when we refit at matched bands and depths. The deep tiers alone, however, should provide the numbers needed to measure the number density and clustering of ultra-bright galaxies at $z\approx10$ within the first few years of the \textit{Roman} mission. If \target is confirmed, the repeated HLTDS observations will enable searches for the lower-luminosity companions expected within the biased haloes of these ultra-luminous galaxies. 

Spectroscopic confirmation of these high-redshift galaxy candidates will also be critical to robustly constrain the number and physical mechanism powering such luminous sources. At $\rm F184\approx25$\,mag \target is challenging to observe with ground-based near-infrared instruments, but its redshift and SED properties are easily measured with JWST/NIRSpec, constraining its Lyman-$\alpha$ break, rest-UV continuum shape and rest-UV lines in just a few hours. At a declination of $-49\degr$, \target is also readily accessible by the Atacama Large Millimetre Array (ALMA), which could observe the predicted [\ion{O}{iii}]\,88\,$\mu$m line in Band~7. This line has been detected in luminous galaxies at $z=11$--14 \citep{Zavala2024,Schouws2025,Witstok2026} and would give an independent redshift, the kinematics of the ionised gas and, combined with the rest-frame optical lines, its metallicity and density. A dust continuum detection or upper limit would constrain the dust mass and obscured star-formation, testing the low attenuation we measure. Our work demonstrates the wide-area imaging capabilities of \textit{Roman} and \textit{Euclid} are opening a tremendous discovery space for the identification and follow-up study of exceptional and rare galaxies in the early Universe.

\begin{acknowledgements}

We thank the \textit{Roman} project and the commissioning team for making these data public, and the organisers and participants of the ``Roman Rally'' at MPIA.
TH and AdG acknowledge funding by the European Union (ERC, FIRST-GIANTS, 101221926). AdG is supported by the Lise Meitner Excellence program of the Max Planck Society.

The Cosmic Dawn Center (DAWN) is funded by the Danish National Research Foundation under grant DNRF140. This work has received funding from the Swiss State Secretariat for Education, Research and Innovation (SERI) under contract number MB22.00072, as well as from the Swiss National Science Foundation (SNSF) through project grant 2000-1-243073. JRW acknowledges that support for this work was provided by The Brinson Foundation through a Brinson Prize Fellowship grant. PD warmly acknowledges support from an NSERC discovery grant (RGPIN-2025-06182).

This work is based on observations made with the NASA Nancy Grace \textit{Roman} Space Telescope. \textit{Roman} is supported by NASA's Science Mission Directorate. The data were obtained from the Mikulski Archive for Space Telescopes at the Space Telescope Science Institute, which is operated by the Association of Universities for Research in Astronomy, Inc., under NASA contract NAS5-26555 for \textit{Roman}. These observations are associated with the Commissioning Program, PID 1062.
This work has made use of the \Euclid\ DR1 data from the \Euclid\ mission of the European Space Agency (ESA), 2026, \url{https://doi.org/10.57780/esa-d079c51} \citep{EuclidDR1doi}, and of the \Euclid\ Q1 data from the \Euclid\ mission of the European Space Agency (ESA), 2025, \url{https://doi.org/10.57780/esa-2853f3b} \citep{EuclidQ1doi}.
This work is based in part on observations made with the \textit{Spitzer} Space Telescope, which was operated by the Jet Propulsion Laboratory, California Institute of Technology, under a contract with NASA. This research has made use of the NASA/IPAC Infrared Science Archive, which is funded by the National Aeronautics and Space Administration and operated by the California Institute of Technology.
This work has made use of data from the European Space Agency (ESA) mission \textit{Gaia} (\url{https://www.cosmos.esa.int/gaia}), processed by the \textit{Gaia} Data Processing and Analysis Consortium (DPAC, \url{https://www.cosmos.esa.int/web/gaia/dpac/consortium}). Funding for the DPAC has been provided by national institutions, in particular the institutions participating in the \textit{Gaia} Multilateral Agreement.
This work is based in part on observations obtained as part of the VISTA Hemisphere Survey, ESO programme 179.A-2010 (PI: McMahon), and on data from the DESI Legacy Imaging Surveys (\url{https://www.legacysurvey.org/acknowledgment/}).
This research made use of \texttt{romancal}, \texttt{eazy-py} \citep{Brammer2008}, \textsc{Bagpipes} \citep{Carnall2018}, \textsc{nautilus} \citep{Lange2023}, \textsc{sep} \citep{Barbary2016}, \textsc{pysersic} \citep{Pasha2023}, \texttt{astropy} \citep{Astropy2013,Astropy2018,Astropy2022}, \texttt{numpy} \citep{Harris2020}, \texttt{scipy} \citep{Virtanen2020}, and \texttt{matplotlib} \citep{Hunter2007}.
\end{acknowledgements}

%

\bibliographystyle{aa} 
\bibliography{ref} 

\begin{appendix}

\section{Fits with a free star formation history and dust law}
\label{app:bagpipes}

To test whether any combination of star formation history and dust can reproduce the photometry at low redshift, we fitted the twelve bands (i.e. \textit{Roman}, \textit{Euclid} and \textit{Spitzer}/IRAC) with \textsc{Bagpipes} \citep{Carnall2018}, using the stellar population models of \citet{Bruzual2003} with nebular emission (ionisation parameter $-4<\log U<-1$) and a free metallicity. The attenuation follows the parametrisation of \citet{Salim2018}, with $0<A_V<8$\,mag, a slope deviation from the \citet{Calzetti2000} curve of $-1.6<\delta<0.4$, a free 2175\,\AA\ bump, and up to three times more attenuation towards stars younger than 10\,Myr. We used four star formation histories: a delayed exponential, a double power law, a burst with a delayed exponential, and two bursts. Each was fitted twice, with the redshift restricted to $0<z<6$ and to $6<z<13$, using the nested sampler \textsc{nautilus} \citep{Lange2023}.

At $z>6$ all four star formation history models converge on $z\sim10.0$ with $\chi^2=13.6$--13.9. At $z<6$ the best fits, with $\chi^2=17.3$, are at $z=1.21$ for the two histories with a delayed exponential component: a starburst of approx. 10\,Myr old with a stellar mass of $10^{8.2}\,M_\odot$ and $A_V=3$--4\,mag, with the slope of the attenuation curve at the steep limit of the prior ($\delta=-1.6$; the curve of the Small Magellanic Cloud has $\delta\approx-0.5$). In this solution the break is produced by a combination of extremely steep reddening and attenuation, together with strong H$\alpha$ emission, which at this redshift lies just redward of F129 at 1.452\,$\mu$m, and contributes to F158 and \JE\ with an observed equivalent width of 4500\,\AA. The other star formation histories result in $\chi^2\geq27$ at $z<6$, at $z\approx2.4$. The Bayesian evidence of the $z=1.21$ solutions is lower than that of the $z>6$ fits with the same history by $\Delta\ln Z=8.4$--9.2. Summing the posteriors of all eight runs, weighted by their evidence, gives $z=9.86^{+0.13}_{-0.16}$ and $P(z<6)=2\times10^{-4}$ for a uniform prior in redshift. The photometry therefore prefers the high-redshift solution, but does not exclude this particular low-redshift one on the basis of $\chi^2$ alone.

\section{\textit{Roman} prism spectrum}
\label{app:prism}

\begin{figure}
    \centering
    \includegraphics[width=\linewidth]{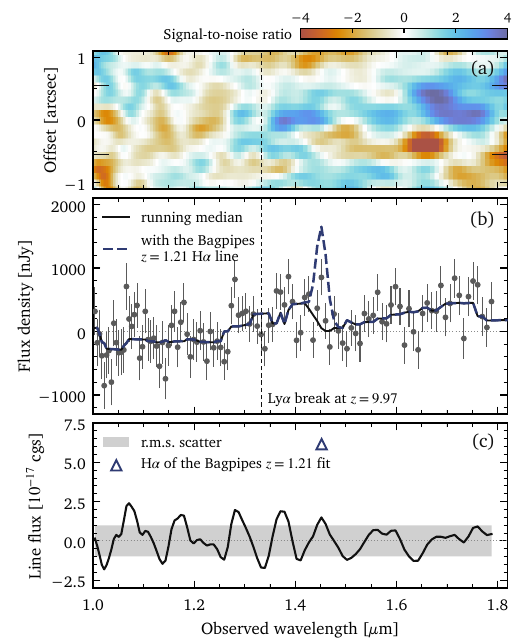}
    \caption{\textit{Roman} prism spectrum of \target. (a) Inverse-variance weighted stack of the six background subtracted two-dimensional spectra, smoothed and plotted as S/N.  (b) Combined one-dimensional spectrum with its running median (solid) and with the H$\alpha$ line predicted by the $z=1.21$ solution added (dashed). (c) Flux of an unresolved emission line fitted at each wavelength; the grey band is the root-mean-square scatter and the triangle the predicted H$\alpha$ flux.}
    \label{fig:prism}
\end{figure}

\textit{Roman} programme 1062 contains six exposures with the WFI prism that cover \target, with a total exposure time of 0.5\,h. We reduced these exposures to Level~2 with \texttt{romancal} 1.2.0 (CRDS context \texttt{roman\_0104}) and extracted the spectrum of the source in each exposure with \texttt{roman-wfi-grizli}\footnote{\url{https://github.com/tHarvey303/roman-wfi-grizli}}, which registers each exposure against \textit{Gaia} stars and performs an optimal extraction with a local background at the predicted position of the trace. The flux scale of the pre-flight calibration was corrected with 17 isolated stars in the same exposures, by factors of 1.6--1.8. The 2D and 1D optimally extracted spectra are shown in panels (a) and (b) of Fig.~\ref{fig:prism}. We note that the formal errors are underestimated and the combined spectrum is too noisy to test for the Lyman break, as the difference between the mean flux densities on either side of 1.33\,$\mu$m is no larger than at 13 of 78 blank positions extracted in the same way. 

We tested specifically for the H$\alpha$ emission predicted by the $z=1.21$ solutions of Appendix~\ref{app:bagpipes}, which would require flux of $6.1\times10^{-17}$\,erg\,s$^{-1}$\,cm$^{-2}$ at 1.452\,$\mu$m, as shown in Fig.~\ref{fig:prism}. We measured the flux of an unresolved line at each pixel of the spectrum, above a running median continuum. At 1.452\,$\mu$m we find $(1.5\pm1.0)\times10^{-17}$\,erg\,s$^{-1}$\,cm$^{-2}$, where the uncertainty is the root-mean-square scatter of the same measurement along the spectrum; the formal uncertainty is $0.7\times10^{-17}$. The predicted line is $4.7\sigma$ above the measurement, and 2.5 times the largest excursion anywhere between 1.0 and 1.8\,$\mu$m, so an error in the wavelength calibration does not change this result.

\end{appendix}

\end{document}